\pdfoutput=1
\documentclass[11pt]{article}

\usepackage[margin=2.4cm]{geometry}
\usepackage{graphicx}
\IfFileExists{siunitx.sty}{\usepackage{siunitx}}{}
\providecommand{\metre}{m}
\providecommand{\milli}{m}
\providecommand{\centi}{c}

\providecommand{\SI}[2]{\ensuremath{#1\,\mathrm{#2}}}

\usepackage{amsmath,amssymb}
\usepackage{booktabs}
\usepackage[hidelinks]{hyperref}
\usepackage[numbers,sort&compress]{natbib}
\usepackage{caption}
\usepackage{xcolor}
\usepackage{microtype}

\newcommand{\lam}{\lambda}
\newcommand{\lamhat}{\hat{\lambda}}
\newcommand{\sootviz}{\textsc{SootViz}}

\title{\bfseries Detonation cell size is a distribution, not a number:\\
an open and reproducible measurement from soot-foil records}

\author{%
  Karthik Thyagarajan\thanks{Corresponding author: \href{mailto:kthyagarajan@strawhatcfd.com}{\texttt{kthyagarajan@strawhatcfd.com}}}\\
  \small Strawhat CFD, Roat\'an, Honduras
  \and
  Josu\'e Melguizo-Gavilanes\\
  \small TU Delft, Shell
}
\date{\today}

\begin{document}
\maketitle

\begin{abstract}
The detonation cell size $\lam$ is the length scale on which most engineering
estimates of detonability rest, yet it is still obtained by eye from a soot
foil and reported as a single number or as a range. The procedure is not
written down in a form another group can execute, and the quantity it produces
discards most of what the record contains. We present \sootviz, an open
measurement of soot-foil records that reports the \emph{distribution} of cell
widths together with three internal checks on its own validity. The two
families of triple-point trajectories are separated with a bank of oriented
matched filters whose angles are fitted per block, so that a pattern which
turns along a record is followed rather than averaged over; the cell width is
then read as the transverse spacing between adjacent trajectories of one
family, each family giving an independent estimate. Because every length in
the pipeline is a fraction of the quantity being measured, the working scale
is found self-consistently, and the resulting curve $\lamhat(c)$ of measured
spacing against assumed scale is shown to be a diagnostic in its own right: a
single cellular scale produces one plateau, and a doubly cellular record
produces two. On synthetic foils of known cell width the method is accurate to
$0.3$--$3.7\,\%$, and recovers both scales of a synthetic double-cellular
lattice to within $5\,\%$. Measured blind from published figures it returns
$7.31$ and $\SI{4.81}{\milli\metre}$ for two dimethyl ether--oxygen foils
reported at $\approx 8$ and $\SI{5}{\milli\metre}$, and reproduces both bounds
and the stated ordering of a three-mechanism study reported only as a range.
On a $\SI{5}{\metre}$ photographed plate the distribution is visibly bimodal,
with two populations that the median falls between and that no single number
or range can express. The implementation, its benchmarks and a browser version
that uploads nothing are released openly, so that a reported cell size can be
reproduced from the record rather than taken on trust.
\end{abstract}

\noindent\textbf{Keywords:} detonation cell size; soot foil; measurement;
cell-size distribution; double cellular structure; reproducibility

% =====================================================================
\section{Introduction}
\label{sec:intro}

The transverse spacing of triple-point trajectories on a soot foil --- the
detonation cell width $\lam$ --- carries more engineering weight than any other
measured property of a detonation. Critical tube diameters, initiation
energies, detonability limits and run-up distances are all estimated from it
through correlations whose inputs are single values of
$\lam$~\citep{lee1984,ng2005}. A quantity used this way ought to be measured in
a stated, repeatable manner. It is not. It is obtained by placing a ruler
against a photographic record and judging which marks belong to a cell, and the
judgement is rarely described beyond a sentence.

Two consequences follow, and both are visible in the literature rather than
hypothetical. First, the same mixture at the same conditions is reported with
cell sizes differing between groups by factors approaching two, and the
discrepancy between measured and computed values is commonly a factor of two to
three for well-characterised systems and four to six for complex
ones~\citep{mevel2018}. Some of that spread is physics --- velocity deficits,
vibrational non-equilibrium, three-dimensional effects --- but part of it is
measurement, and the two cannot presently be separated because the measurement
is not reproducible. Second, the number is frequently not reported as a number
at all. \citet{taileb2020} give \emph{a range}, $0.9\,\mathrm{mm} \le
\lam_{\mathrm{num}} \le 1.9\,\mathrm{mm}$, across three chemical mechanisms;
\citet{mevel2018} quote cell sizes ``on the order of'' $8$ and
$\SI{5}{\milli\metre}$; \citet{presles1996} note an uncertainty of about
$30\,\%$ on the main cell size of an irregular record. These are honest
statements about an imprecise measurement, but a range over mechanisms is not a
distribution, and an order-of-magnitude qualifier cannot be propagated into a
correlation.

The difficulty is not that practitioners are careless. It is that a soot foil
does not contain \emph{a} cell width. It contains a population of cell widths,
and in some mixtures it contains two populations at once. The so-called double
cellular structure, established experimentally in gaseous nitromethane and its
mixtures with oxygen~\citep{presles1996,sturtzer2004} and in
fuel--$\mathrm{NO_2/N_2O_4}$ systems~\citep{joubert2008}, and reproduced
numerically~\citep{khasainov2013,davidenko2011}, consists of large cells
completely filled by much smaller ones, the two scales differing by one to two
orders of magnitude. \citet{sturtzer2004} report $\lam_2$ more than two orders
of magnitude larger than $\lam_1$ for nitromethane. No single number describes
such a record, and reporting one silently selects a scale.

\subsection*{Forty years of automation}

Automating the measurement is not a new idea, and the difficulty above has
been recognised since the 1980s. The approaches fall into three families,
each with a characteristic strength and a characteristic blind spot.

\paragraph{Transform methods.} \citet{shepherd1986} and \citet{shepherd1988}
obtained the cell width from the two-dimensional power spectral density of a
digitised foil, taking the dominant width from a one-dimensional projection
of the spectrum; \citet{lee1993dsp} and \citet{lee1995} used one- and
two-dimensional autocorrelation of the same records. These methods are
objective, fast, and essentially free of adjustable quantities, which is why
they have endured. Their limitation is structural rather than accidental: a
spectrum or an autocorrelation returns \emph{one} dominant periodicity by
construction. It cannot report that a record carries two cellular scales, and
it has no means of distinguishing the periodicity of the cells from the
periodicity of their grouping. The latter is not a hypothetical failure: on
the photographed plate analysed in Sec.~\ref{sec:distribution},
autocorrelation of the cleaned record returns $0.52$--\SI{0.59}{\metre} where
the cell width is \SI{0.181}{\metre}, an error of a factor of three in a
direction that looks entirely plausible on inspection.

\paragraph{Segmentation methods.} A second family identifies the cells
themselves as closed regions. \citet{jalontzki2025} binarise the record after
contrast-limited adaptive histogram equalisation, a grey dilation and an
illumination-normalising division, detect closed contours, and search for the
admissible contour-area bounds that maximise the number of four-corner
junctions; the approach yields distributions of cell width \emph{and} cell
length, which transform methods do not. It appeared while the present work
was in preparation and is close enough to it to require a direct comparison,
which we give in Sec.~\ref{sec:related}.

\paragraph{Learned methods.} Most recently, \citet{sharma2025} applied machine
learning to the statistical analysis of cells from soot foils. Learned
approaches are attractive precisely where hand-designed rules struggle, on
degraded and irregular records, and they will likely outperform fixed
pipelines on those. The cost is that the mapping from image to cell size is
carried in fitted weights: it is reproducible in the sense that the same
network returns the same answer, but it is not inspectable, it depends on the
corpus the network was trained on, and a disagreement between two laboratories
cannot be traced to a step. For a quantity whose purpose is to be compared
between laboratories and across decades, that is a real cost, and it is the
reason the present work is deliberately deterministic (Sec.~\ref{sec:nobox}).

\medskip
\noindent
It is worth recording that \citet{jalontzki2025} reach the same diagnosis we
do --- that manual measurement carries subjective errors of up to $100\,\%$,
that ``there are no standardized approaches'' for deriving cellular-structure
images, and that a standardised method is needed --- from an entirely
independent direction. Two groups converging on the same conclusion about the
state of the metric is itself evidence about the state of the metric.

\subsection*{What this paper adds}

Against that background, what remains missing is a measurement that

\begin{enumerate}
\setlength{\itemsep}{1pt}
\item is specified precisely enough to be executed by someone else;
\item reports the \emph{distribution} rather than a summary of it;
\item is validated against records whose cell width is known by construction,
      rather than against manual measurement, which is the reference the
      literature itself describes as unreliable;
\item states whether the record supports a single cell size at all, and how
      many cellular scales it carries;
\item carries no quantity that must be set by eye for each record, and no
      fitted weights, so that a disagreement can be traced to a step rather
      than attributed to a tool;
\item and is available as software rather than as a description.
\end{enumerate}

\noindent
This paper supplies one. Our concern here is deliberately narrow: we make no claim about detonation
physics, and we use published records only as test material against which a
measurement procedure can be checked.

Section~\ref{sec:what} sets out what a soot foil contains and which of its
features defeat the obvious algorithms. Section~\ref{sec:method} describes the
measurement. Section~\ref{sec:checks} describes the three internal checks that
accompany every result, which we regard as inseparable from the number itself.
Section~\ref{sec:validation} sets out the validation as a protocol with a
fixed sequence of inspectable steps, and applies it to synthetic records of
known cell width and to published figures alike.
Section~\ref{sec:results} reports the results for every record we could obtain
with a determinable scale, including the distributions themselves, and
quantifies how much of the published corpus remains open to re-measurement.
Section~\ref{sec:distribution} makes the central argument quantitatively.
Section~\ref{sec:multiscale} shows that the scale search doubles as a detector
of multi-scale structure and applies it to doubly cellular records.
Section~\ref{sec:tool} describes availability.

% =====================================================================
\section{What a soot foil contains}
\label{sec:what}

A soot foil records the trajectories of triple points as they scour or deposit
soot on a plate. The trajectories fall into two families, one running up the
channel and one down, and their intersections bound the diamond-shaped cells.
The cell width is the distance between adjacent trajectories \emph{of the same
family}, measured transversely to the direction of propagation. Three
properties of real records defeat the algorithms one would reach for first.

\paragraph{The lattice is sheared.} The two families need not make equal and
opposite angles with the axis, and on a long record the angles vary along the
plate. When they differ, the trajectory that bounds a cell transversely is not
the one lying directly above it, so any rule based on nearest neighbours above
a site produces a tail of spurious wide cells. The families must therefore be
separated before anything is measured, and their orientations fitted locally
rather than globally.

\paragraph{Cells group.} Real cellular fronts organise into patches of similar
size, and the strongest periodicity in the raw image is often that of the
grouping rather than of the cell. Spectral and autocorrelation estimators are
attracted to it. On the photographed plate of Sec.~\ref{sec:distribution},
autocorrelation of the cleaned image returns $0.52$--$\SI{0.59}{\metre}$ where
the cell width is $\SI{0.181}{\metre}$ --- an error of a factor of three, in a
direction that looks plausible on inspection.

\paragraph{Structure may exist at more than one scale.} In the doubly cellular
systems cited above, a fine network fills the large cells everywhere, not
merely in the first half as in the sub-structure of ordinary unstable
mixtures~\citep{manzhalei1977}. A measurement that returns one number is not
wrong about such a record so much as silent about it, and nothing in the number
indicates which scale was selected.

% =====================================================================
\section{Measurement}
\label{sec:method}

\subsection{Pipeline}

The record is supplied with its physical extent; an image without a scale
cannot be measured. The steps are as follows.

\begin{enumerate}
\item \textbf{Clean.} A grey opening followed by a closing removes dust and
pits. The contrast is then equalised by subtracting a local mean and dividing
by a local standard deviation over a window several cells wide. The window
matters: equalising at the scale of a cell removes the pattern together with
the illumination. It is chosen from the record by trying several candidates and
keeping the one that best preserves structure at the scale of a cell while
suppressing variation over many cells.

\item \textbf{Ridge map.} A difference of Gaussians, signed according to
whether the trajectories are dark (numerical foils, usually maximum-pressure
plots) or bright (plates on which soot is scoured along a track). The sign is
read from the record: trajectories are thin and what lies between them is the
wide interior of a cell, so the correct sign yields a concentrated,
positively skewed ridge map while the incorrect one spreads its response over
the interiors. The skewness separates the two cleanly, typically $2.2$ against
$0.8$.

\item \textbf{Oriented filter bank.} Line matched filters from $-70^\circ$ to
$+70^\circ$ in $5^\circ$ steps, each smoothing along its own direction and not
across it, so that a trajectory responds to the filters aligned with it and to
no others. Angles are measured in image coordinates.

\item \textbf{Local angles, global measurement.} The two modal angles of the
bank are fitted within blocks large enough to contain several cells, and the
per-block responses are blended with a partition of unity into two continuous
fields, one per family. Spacings are then read along full-height cuts through
those fields. Measuring inside a block biases the result low, because peak
prominence is judged against each cut's own maximum and a short cut makes weak
maxima appear prominent.

\item \textbf{Spacings.} Along each vertical cut, a peak in a family field is
one trajectory of that family crossing the cut; the gap between consecutive
peaks is one cell width. Every value entering the reported distribution is such
a gap, and nothing else enters it.
\end{enumerate}

\subsection{Choice of working scale}
\label{sec:scale}

Every length in the pipeline --- filter width and length, smoothing, minimum
separation --- is a fraction of the cell width, which is the quantity being
sought. The scale must therefore be chosen self-consistently rather than
assumed. Writing $\lamhat(c)$ for the spacing measured under the assumption
that the cell width is $c$, the behaviour has two regimes. Once the filters are
fine enough to separate adjacent trajectories, $\lamhat$ is flat: the answer
stops depending on the assumption, which is the signature of a resolved
measurement. Below that, filters finer than the pattern subdivide real spacings
and $\lamhat$ follows $c$ downwards. Descending from coarse scales, we take the
knee: the coarsest $c$ whose measured spacing is consistent with the scale used
to measure it, $\lamhat(c) \ge 0.85\,c$.

Two simpler rules were implemented first and both fail in ways worth recording.
Fixed-point iteration terminates wherever its own tolerance happens to bite,
and on a noisy synthetic foil returned $\SI{1.8}{\milli\metre}$ for a true
$\SI{3.0}{\milli\metre}$. Root-finding on $\lamhat(c)-c$ appears more
principled, but on a regular lattice there is no root near the answer ---
$\lamhat$ remains flat while $c$ falls past it --- and the only root lies deep
in the subdividing regime, returning $\SI{1.5}{\milli\metre}$ for a lattice
constructed with $\SI{2.5}{\milli\metre}$ cells. The curve $\lamhat(c)$ is
written out with every measurement, and Sec.~\ref{sec:multiscale} shows that it
carries more information than the single value extracted from it.

\subsection{Working resolution}
\label{sec:resolution}

What governs the analysis is not how many pixels a record has but how many
pixels a cell spans. A record is therefore resampled so that a cell always
spans a fixed number of pixels, here $96$. The reason is concrete: the
cross-track filter is $0.017$ of a cell, so on a plate whose cells span
$45\,\mathrm{px}$ it would be $0.8\,\mathrm{px}$ wide --- below one pixel, and
therefore no longer a filter at all. Resampling such a record upwards adds no
information, but it allows the designed filter to exist. On the photographed
plate of Sec.~\ref{sec:distribution} this step took the disagreement between
the two families from $19\,\%$ to $2\,\%$. A consequence is that the answer
does not depend on how finely the record happened to be scanned, which we
verify in Sec.~\ref{sec:resindep}.

% =====================================================================
\section{Determinism, and what is and is not a free parameter}
\label{sec:nobox}

A measurement intended to be compared between laboratories should be auditable
in the strict sense: given the same record, any implementation of the stated
rules should return the same number, and a disagreement should be traceable to
a step rather than to the tool as a whole. This section states precisely in
what sense the present method meets that requirement, and --- equally
important --- in what sense it does not.

\subsection{What the pipeline is}

Every operation in Sec.~\ref{sec:method} is a fixed, closed-form image
operation: grey opening and closing, local mean and standard deviation,
differences of Gaussians, rotations, separable convolutions, peak detection by
prominence on a one-dimensional profile, and medians. There is no stochastic
component, no iteration to an unspecified fixed point, no fitted weight, and
no training corpus. The pipeline is a deterministic function of the record and
its physical extent. Both halves of that statement are asserted in the
released test suite rather than left to the reader: one test requires that
two runs on the same record return bit-identical spacings, and another that
the same record declared in millimetres and in centimetres returns the same
physical cell width, which it must if no length in the pipeline is tied to the
scan. Every intermediate --- the cleaned record, the ridge map, the per-block
angles, the family fields, the crossings, the spacings --- is written to disk
and can be examined independently of the final number.

This is a weaker property than correctness and we do not confuse the two. A
deterministic method can be deterministically wrong. What determinism buys is
that being wrong is \emph{locatable}: the overlay of Step~4 shows which
crossings produced the distribution, and a reader who disputes the number can
point at the step that produced the disagreement.

\subsection{Dimensionless constants, not tuned lengths}

The pipeline does contain constants, and it would be misleading to claim
otherwise. What matters is their character. Every length in the pipeline is
expressed as a fraction of the cell width --- the cross-track filter is
$0.017$ of a cell, the along-track filter $0.24$, the contrast window a few
cells, the minimum separation of two trajectories $0.22$ --- and the cell
width is itself determined from the record by the rule of
Sec.~\ref{sec:scale}. Three consequences follow.

First, \emph{no length is specified in pixels}. A quantity given in pixels is
a statement about the scan, not about the physics, and it must be re-chosen
whenever the scan changes. The working resolution of
Sec.~\ref{sec:resolution} is not an exception: $96$ pixels per cell is not
selected by trial but follows from requiring the thinnest filter in the
pipeline, $0.017$ of a cell, to span about two pixels, below which it ceases
to act as a filter at all. Had the cross-track fraction been chosen
differently, the working resolution would follow it.

Second, \emph{no constant is adjusted per record}. Every entry in
Table~\ref{tab:records} --- synthetic foils, four published studies and a
photographed plate spanning cell widths from \SI{0.88}{\milli\metre} to
\SI{0.18}{\metre}, a range of $200$ --- was measured with identical settings.
Where a record required an exception, it would be stated; none did.

Third, the scale is not a parameter but a result. The quantity that would
otherwise be the principal free parameter of such a method, the size of the
structure being looked for, is determined from the record itself and reported
with the answer.

\subsection{Sensitivity to the constants}
\label{sec:sensitivity}

A claim of this kind is empty unless the dependence is quantified, so
Table~\ref{tab:sensitivity} varies each constant about its default, one at a
time, on a record of known cell width and on a published record.

\begin{table}[htbp]
\centering
\caption{One-at-a-time variation of every constant of the pipeline about its
default value. Entries are the change in the reported cell width.}
\label{tab:sensitivity}
\footnotesize
\begin{tabular}{@{}lrrrrr@{}}
\toprule
constant & default & value & \multicolumn{1}{c}{synthetic} & \multicolumn{1}{c}{lean DME--O$_2$} \\
\midrule
consistency threshold & $0.85$ & $0.8$ & +0.0\,\% & +0.0\,\% \\
 &  & $0.9$ & +0.0\,\% & -7.0\,\% \\
\addlinespace[2pt]
pixels per cell & $96$ & $72$ & -0.1\,\% & -0.6\,\% \\
 &  & $128$ & +0.0\,\% & -0.7\,\% \\
\addlinespace[2pt]
filter width / cell & $0.017$ & $0.014$ & +0.0\,\% & +0.0\,\% \\
 &  & $0.021$ & +0.0\,\% & +0.0\,\% \\
\addlinespace[2pt]
filter length / cell & $0.24$ & $0.2$ & -1.4\,\% & +0.0\,\% \\
 &  & $0.29$ & +0.0\,\% & -1.2\,\% \\
\addlinespace[2pt]
peak prominence & $0.12$ & $0.09$ & -1.4\,\% & -10.8\,\% \\
 &  & $0.15$ & +0.0\,\% & +1.2\,\% \\
\addlinespace[2pt]
min.\ separation / cell & $0.22$ & $0.18$ & +0.0\,\% & +0.0\,\% \\
 &  & $0.27$ & +0.0\,\% & +0.0\,\% \\
\addlinespace[2pt]
block size / cell & $2.5$ & $2$ & +0.0\,\% & +0.0\,\% \\
 &  & $3.5$ & +0.0\,\% & +0.0\,\% \\
\addlinespace[2pt]
\midrule
default value &&& 2.49\,mm & 7.31\,mm \\
\bottomrule
\end{tabular}

\end{table}

\noindent
On the record whose cell width is known by construction, no constant moves the
answer by more than $1.4\,\%$, and most move it not at all: the measurement is
insensitive to its own settings on a well-formed pattern. On the published
record the picture is more informative. Five of the seven constants move the
answer by at most $1.2\,\%$, but two do not. Raising the consistency threshold
from $0.85$ to $0.90$ costs $7.0\,\%$, and lowering the peak prominence from
$0.12$ to $0.09$ costs $10.8\,\%$.

Those two deserve to be stated rather than buried, and they are the two one
would predict. The consistency threshold decides where the knee of the plateau
is declared, so on a record whose plateau is short --- as a real, somewhat
irregular foil's is --- it selects between neighbouring points on a sloping
curve. The prominence decides which maxima along a cut count as trajectory
crossings, so lowering it admits weaker features and subdivides spacings. Both
therefore act through mechanisms the method already reports: a record on which
they matter is a record with a high scale sensitivity, which is flagged with
the result.

The magnitude is worth putting in context rather than defending. A $7$--$11\,\%$
dependence on a deliberately perturbed constant is smaller than the
interquartile range of the same measurement ($5.86$--\SI{8.33}{\milli\metre}
for this record), smaller than the $-9\,\%$ agreement with the value its
authors report, and far smaller than the factor-of-two spread between
laboratories that motivates the paper. It is nevertheless a real dependence,
and it is the reason the constants are published with the method rather than
embedded in it.

\subsection{The one genuinely empirical choice}

Honesty requires isolating the exception. The consistency threshold of
Sec.~\ref{sec:scale}, $\lamhat(c) \ge 0.85\,c$, is not derived; it is the
value at which the knee of a plateau is declared, and it was selected as the
compromise that minimised the worst-case error across the validation set. It
is therefore calibrated, in the sense that a different validation set could
have produced a slightly different value, and Table~\ref{tab:sensitivity}
reports what it costs. We prefer to name it than to present the pipeline as
free of choices.

\subsection{What this does not claim}

It does not claim that the method is more accurate than a learned one. On
degraded records a network trained on many foils may well do better, and
Sec.~\ref{sec:related} records that on real foils a contour-based method
achieves agreement with reported values comparable to ours. The claim is
narrower and, we think, appropriate to a measurement standard: that the
procedure can be written down, that it contains nothing that must be set by
eye for each record, that its dependence on its own constants is published,
and that any of its intermediate steps can be disputed on the evidence it
leaves behind.

\section{Checks that accompany the number}
\label{sec:checks}

A measurement of this kind can fail quietly: if the geometry is read wrongly a
number still emerges and still looks plausible. Three checks are therefore
reported with every result, and we consider a cell size quoted without them to
be incomplete.

\paragraph{Family agreement.} The two families are independent measurements of
the same quantity. The difference between their medians is an error bar, not a
diagnostic to be dismissed; above about $15\,\%$ the geometry has not been read
correctly over part of the record.

\paragraph{Alignment.} For every measured crossing, the percentile rank of
ridge strength at that point within its own column, where $50$ would be chance.
This is evaluated against the ridge map, which the cuts never see --- they are
taken on the oriented family fields --- so it is an independent check that the
measurement follows the record rather than the filters. Clean records score
near $90$; the high seventies still indicates that the cuts are finding soot
tracks.

\paragraph{Scale sensitivity.} The variation of $\lamhat$ over neighbouring
steps of the scale search. Near zero means the record supports a sharp cell
width. A large value is not necessarily an error: it is the signature of a
record carrying structure over a range of scales, and it is the signal to quote
a distribution together with the scale at which it was taken.

A fourth, blunter guard is worth stating because it illustrates a failure mode
that the checks above cannot catch. The ridge map is normalised by its own
maximum, so an image containing no pattern at all has its floating-point
round-off amplified to full scale and then measured; a blank frame returned a
confident $\SI{1.88}{\milli\metre}$ with an alignment of $89$, because the cuts
and the ridge map saw the same amplified noise. Records without contrast are
now rejected outright.

% =====================================================================
\section{Validation methodology}
\label{sec:validation}

A measurement is only as good as the evidence it leaves behind. We therefore
set out the validation as a protocol with a fixed sequence of steps, each of
which produces an artefact that can be inspected, and we apply exactly the
same protocol to synthetic records, to published numerical foils, to a
photographed plate and to doubly cellular records. Nothing is tuned per
record: the same defaults are used throughout, and where a record requires an
exception it is stated.

\subsection{The protocol}
\label{sec:protocol}

\begin{description}
\item[Step 1 --- supply the record with its physical extent.] An image alone
cannot be measured, because every length in the pipeline is physical. For a
published figure the extent is taken from the stated image width, from an
axis, or from a scale bar, and which of the three was used is recorded.

\item[Step 2 --- clean.] Despeckle, then equalise contrast over a window
several cells wide, the window being chosen from the record
(Sec.~\ref{sec:method}). The artefact is a before-and-after pair; a window
chosen too narrow is visible immediately as a loss of the pattern itself.

\item[Step 3 --- fit the families.] Ridge map, oriented filter bank, and two
modal angles per block. The artefact is the block grid annotated with its
fitted angles, which shows directly whether the pattern turns along the record
and whether any block has failed to find two families.

\item[Step 4 --- place the crossings.] Vertical cuts through each blended
family field; a peak is one trajectory crossing a cut. The artefact is the
overlay of those crossings on the cleaned record. This is the step at which a
wrong measurement becomes visible, and it is the step a user is asked to
approve before any number is shown.

\item[Step 5 --- form the distribution.] Consecutive crossings on a cut give
one spacing each. The artefact is the histogram, together with the same
histogram separated into the two families.

\item[Step 6 --- check.] Family agreement, alignment and scale sensitivity
(Sec.~\ref{sec:checks}), reported as numbers beside the result.

\item[Step 7 --- count the scales.] The curve $\lamhat(c)$, which states how
many cellular scales the record supports and at which scale the reported value
was taken (Sec.~\ref{sec:multiscale}).
\end{description}

\begin{figure}[htbp]
\centering
\includegraphics[width=\textwidth]{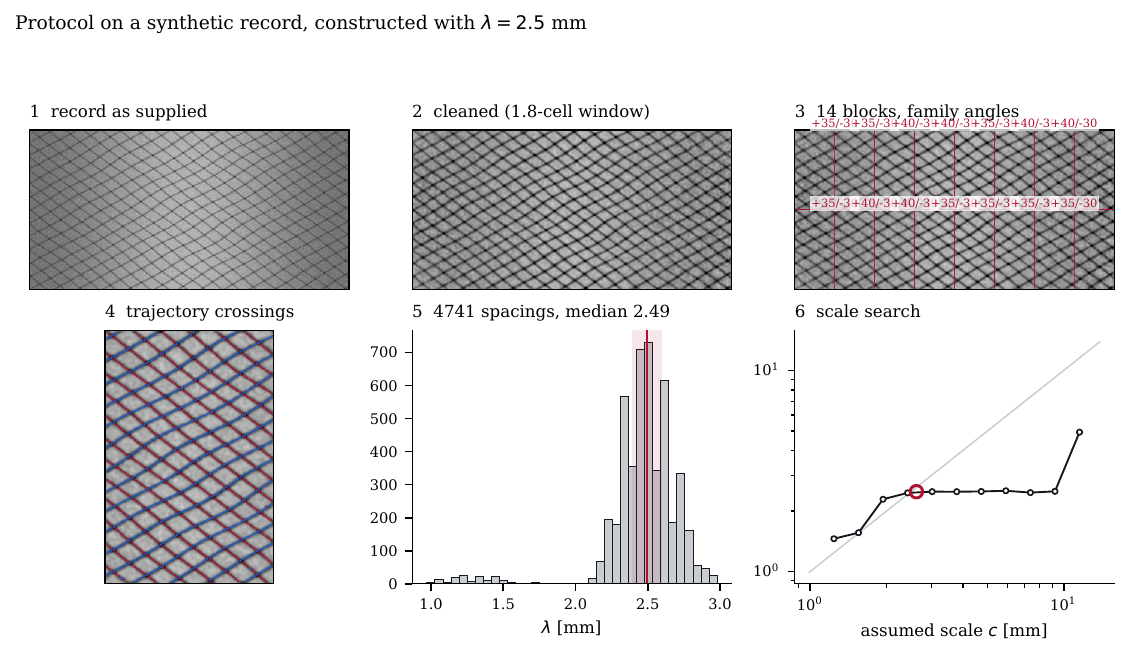}
\caption{The protocol on a synthetic record constructed with
$\lam = \SI{2.5}{\milli\metre}$. Panels follow Steps 1--7 of
Sec.~\ref{sec:protocol}: the record, the cleaned record, the fitted blocks
with their family angles, the measured crossings over a few cells, the
distribution of spacings, and the scale search with the selected point
circled.}
\label{fig:steps-synth}
\end{figure}

\begin{figure}[htbp]
\centering
\includegraphics[width=\textwidth]{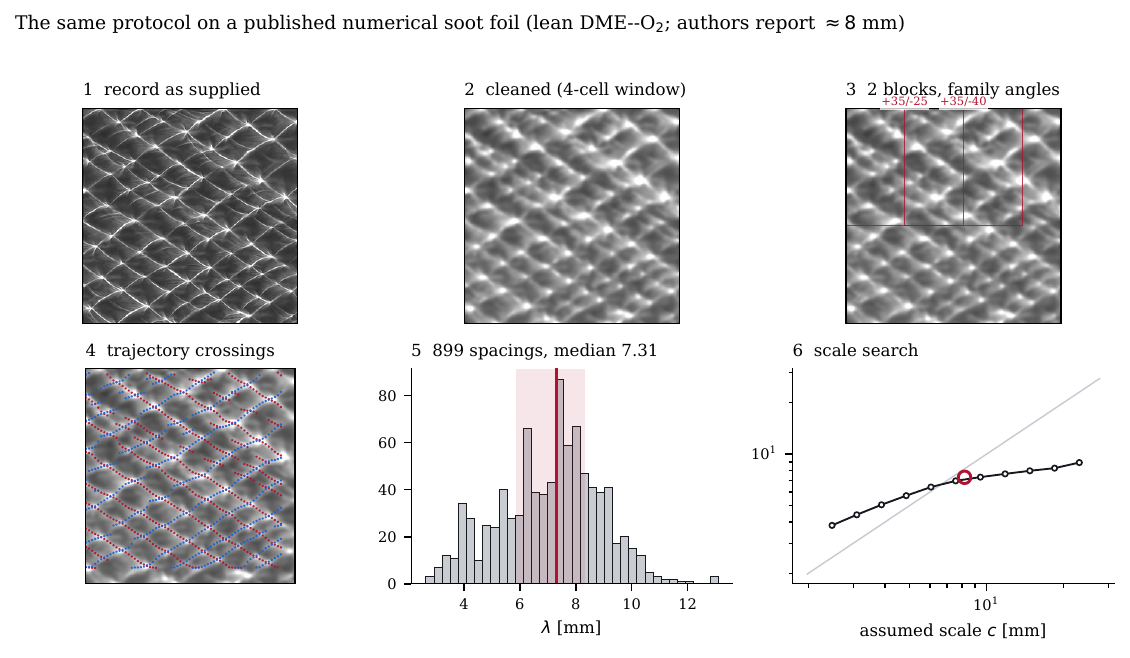}
\caption{The same protocol, same defaults, applied to a published numerical
soot foil of lean dimethyl ether--oxygen~\citep{mevel2018}, for which the
authors report a cell size of approximately \SI{8}{\milli\metre}.}
\label{fig:steps-real}
\end{figure}

Figures~\ref{fig:steps-synth} and~\ref{fig:steps-real} show the protocol
applied to a synthetic record of known cell width and to a published numerical
foil. The two are deliberately shown in the same layout: the point of the
protocol is that a real record is not treated differently from one whose
answer is known.

\subsection{Synthetic records of known cell width}

Synthetic foils are the only test in which the answer is known exactly. Two
families of tracks are laid down at prescribed angles and spacing, with
controlled lattice jitter, additive noise, track contrast and large-scale
illumination variation. Table~\ref{tab:synth} reports the four standard cases.

\begin{table}[htbp]
\centering
\caption{Synthetic foils of known cell width. Alignment is the median
percentile rank of ridge strength at the measured crossings ($50$ = chance).}
\label{tab:synth}
\small
\begin{tabular}{lrrrrr}
\toprule
case & true $\lam$ & measured & error & families & alignment \\
\midrule
regular                        & 2.50 & 2.49 & $-0.3\,\%$  & $1\,\%$ & 93 \\
sheared (asymmetric families)  & 2.50 & 2.49 & $-0.3\,\%$  & $1\,\%$ & 92 \\
irregular ($0.20\,\lam$ jitter)& 2.00 & 1.93 & $-3.7\,\%$  & $0\,\%$ & 89 \\
noisy, low contrast            & 3.00 & 2.55 & $-15.0\,\%$ & $2\,\%$ & 90 \\
\bottomrule
\end{tabular}
\end{table}

\subsection{Degradation}

Table~\ref{tab:degrade} applies each defect of a real plate separately to one
known lattice. Uneven illumination, heavy soot grain and faint tracks each cost
under one per cent, which is what the cleaning stage is for. Only genuine
irregularity of the front moves the answer appreciably, and only the
accumulation of every defect at once costs more than a few per cent. Alignment
remains near $90$ throughout: even where the value drifts, the measurement is
still following the record rather than inventing structure.

\begin{table}[htbp]
\centering
\caption{One known $\SI{3.00}{\milli\metre}$ lattice, degraded.}
\label{tab:degrade}
\small
\begin{tabular}{lrrrr}
\toprule
degradation & measured & error & alignment & families \\
\midrule
clean                              & 3.01 & $+0.4\,\%$  & 93 & $0\,\%$ \\
uneven illumination (strong vignette) & 3.01 & $+0.4\,\%$  & 92 & $1\,\%$ \\
heavy soot grain                   & 2.98 & $-0.8\,\%$  & 91 & $0\,\%$ \\
faint tracks ($0.22$ contrast)     & 3.01 & $+0.4\,\%$  & 93 & $0\,\%$ \\
irregular front ($0.30\,\lam$ jitter) & 2.83 & $-5.5\,\%$  & 89 & $1\,\%$ \\
all of them at once                & 2.52 & $-16.0\,\%$ & 90 & $12\,\%$ \\
\bottomrule
\end{tabular}
\end{table}

\subsection{Independence of scan resolution}
\label{sec:resindep}

Because the analysis is performed at a fixed number of pixels per cell
(Sec.~\ref{sec:resolution}), the same record measured from scans differing by a
factor of $16$ in pixel count returns $0.181$ and $\SI{0.184}{\metre}$, a
difference of $2\,\%$. Before that step was introduced the same comparison gave
$0.162$ against $\SI{0.184}{\metre}$, a difference of $13\,\%$. A measurement
whose value depends on scanner settings cannot be compared between groups.

\section{Results}
\label{sec:results}

\begin{figure}[htbp]
\centering
\includegraphics[width=\textwidth]{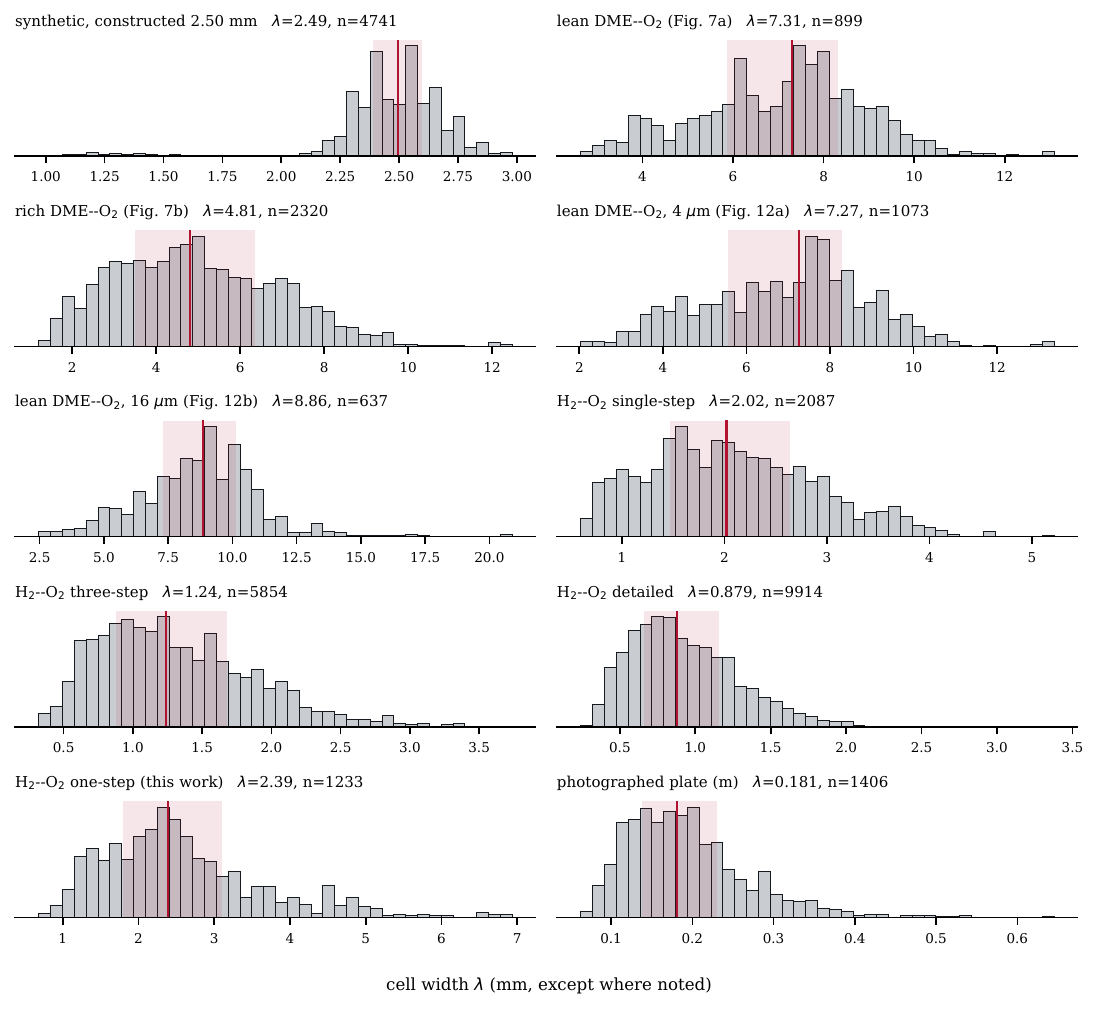}
\caption{The measured distributions. Vertical line: the median; shaded band:
the interquartile range. These are the results; the single values quoted in
the literature for the same records are summaries of distributions like
these, and in several cases summaries of distributions that are not
unimodal.}
\label{fig:distributions}
\end{figure}

The protocol of Sec.~\ref{sec:protocol} was applied unchanged to every record
we could obtain with a determinable physical scale, drawn from four published
studies together with records of our own. Table~\ref{tab:records} collects the
outcome and Fig.~\ref{fig:distributions} shows the distributions, which are
the results proper; the medians in the table are summaries of them. Every
number in both is written directly from the measurement output rather than
transcribed.

\begin{table}[htbp]
\centering
\caption{All records measured with the protocol of Sec.~\ref{sec:protocol},
with the value the source reports for the same record where one is given.
Widths are in millimetres unless marked. ``fam.'' is the disagreement between
the two families and ``align.'' the median percentile rank of ridge strength
at the measured crossings ($50$ = chance). $\dagger$: the record falls below
the resolvability threshold of Sec.~\ref{sec:remeasure} and its scale search
shows no plateau; the value is given for completeness and should not be
quoted as a cell size.}
\label{tab:records}
\footnotesize
\begin{tabular}{@{}llrrrrrr@{}}
\toprule
src. & record & reported & meas. & IQR & $n$ & fam. & align. \\
\midrule
--- & synthetic, constructed & 2.50 (constructed) & 2.49 & 2.39--2.60 & 4741 & $0\,\%$ & 92 \\
\citep{mevel2018} & lean DME--$\mathrm{O_2}$, Fig.~7a & $\approx 8$ & 7.31 & 5.86--8.33 & 899 & $14\,\%$ & 86 \\
\citep{mevel2018} & lean DME--$\mathrm{O_2}$, Fig.~12a ($4\,\mu$m) & $\approx 8$, as Fig.~7a & 7.27 & 5.55--8.28 & 1073 & $12\,\%$ & 88 \\
\citep{mevel2018} & lean DME--$\mathrm{O_2}$, Fig.~12b ($16\,\mu$m) & ``as 4\,$\mu$m'' & 8.86 & 7.29--10.14 & 637 & $3\,\%$ & 89 \\
\citep{mevel2018} & rich DME--$\mathrm{O_2}$, Fig.~7b & $\approx 5$ & 4.81 & 3.50--6.34 & 2320 & $5\,\%$ & 89 \\
\citep{taileb2020} & $\mathrm{H_2}$--$\mathrm{O_2}$ single-step & 0.9--1.9 (range) & 2.02 & 1.47--2.64 & 2087 & $5\,\%$ & 90 \\
\citep{taileb2020} & $\mathrm{H_2}$--$\mathrm{O_2}$ three-step & 0.9--1.9 (range) & 1.24 & 0.88--1.68 & 5854 & $10\,\%$ & 90 \\
\citep{taileb2020} & $\mathrm{H_2}$--$\mathrm{O_2}$ detailed & 0.9--1.9 (range) & 0.88 & 0.66--1.16 & 9914 & $11\,\%$ & 88 \\
this work & $\mathrm{H_2}$--$\mathrm{O_2}$ one-step & --- & 2.39 & 1.79--3.10 & 1233 & $11\,\%$ & 89 \\
\citep{davidenko2011} & rich $\mathrm{H_2}$--$\mathrm{NO_2/N_2O_4}$, Fig.~7c$^{\dagger}$ & doubly cellular & 0.68 & 0.53--0.92 & 12677 & $3\,\%$ & 90 \\
this work & photographed plate, $5\times1$\,m & --- & 0.18\,m & 0.14--0.23 & 1406 & $2\,\%$ & 82 \\
\bottomrule
\end{tabular}

\end{table}

\subsection{Agreement with values reported by the original authors}

Three comparisons are available in which the authors of a record state a value
for it.

\citet{mevel2018} quote cell sizes of the order of $8$ and
\SI{5}{\milli\metre} for lean and rich dimethyl ether--oxygen. Measured from
their published foils the values are $7.31$ and \SI{4.81}{\milli\metre}, that
is $-9\,\%$ and $-4\,\%$.

\citet{taileb2020} report a single range, $0.9$--\SI{1.9}{\milli\metre}, across
three chemical mechanisms, together with the statement that detailed chemistry
gives the smaller cell. The three panels measure $2.02$, $1.24$ and
\SI{0.88}{\milli\metre}: the bounds are reproduced and so is the ordering,
from a report that contained neither per-panel value.

\citet{mevel2018} also show the same simulation twice, in their Figs.~7a
and~12a. Measured independently, with the physical scale taken from the stated
image width in one case and from a scale bar in the other, the two give $7.31$
and \SI{7.27}{\milli\metre}. The agreement to $0.5\,\%$ is a repeatability
check on real published material rather than on synthetic data, and it
isolates the measurement from the record: two renderings of one simulation,
scaled by two different means, return the same cell size.

\subsection{A qualitative claim made quantitative}

The resolution study of \citet{mevel2018} concludes from their Fig.~12 that
``it is clear from the figure that cells are roughly of the same size'' and
that a fourfold refinement ``does not strongly modify the cell size''. That
conclusion carries weight in their argument, since it excludes under-resolution
as the cause of a six- to sevenfold discrepancy with experiment. Measured, the
two panels give \SI{7.27}{\milli\metre} at $4\,\mu$m and
\SI{8.86}{\milli\metre} at $16\,\mu$m, a difference of $22\,\%$ with the
coarser grid giving the larger cells. The authors' qualitative reading is
confirmed --- $22\,\%$ is indeed small beside a factor of six --- but it is now
a number that can be propagated, compared against other resolution studies, or
contradicted.

This is the practical case for the tool. The claim was never in doubt; what
was missing was the means to state it as a quantity.

\subsection{Re-measurability of published records}
\label{sec:remeasure}

Two of the four studies we drew on could not be measured at all, and the
reason is worth quantifying rather than merely noting.
Table~\ref{tab:resolution} gives, for each record, the number of pixels per
cell at which it is published. Below roughly twelve pixels per cell the
cross-track filter cannot be formed even after resampling, because the
information is not present; above about thirty the measurement is
unconstrained by resolution.

\begin{table}[htbp]
\centering
\caption{Pixels per cell as published, and whether the record could be
measured. The threshold is a property of the archived figure, not of the
method.}
\label{tab:resolution}
\small
\begin{tabular}{llrl}
\toprule
record & scale from & px per cell & outcome \\
\midrule
lean DME--$\mathrm{O_2}$, Fig.~7a & image width & 65 & measured \\
lean DME--$\mathrm{O_2}$, Fig.~12a ($4\,\mu$m) & scale bar & 93 & measured \\
lean DME--$\mathrm{O_2}$, Fig.~12b ($16\,\mu$m) & scale bar & 113 & measured \\
rich DME--$\mathrm{O_2}$, Fig.~7b & image width & 43 & measured \\
$\mathrm{H_2}$--$\mathrm{O_2}$ single-step & image width & 46 & measured \\
$\mathrm{H_2}$--$\mathrm{O_2}$ three-step & image width & 28 & measured \\
$\mathrm{H_2}$--$\mathrm{O_2}$ detailed & image width & 20 & measured \\
$\mathrm{H_2}$--$\mathrm{O_2}$ one-step & domain size & 64 & measured \\
rich $\mathrm{H_2}$--$\mathrm{NO_2/N_2O_4}$, Fig.~7c & image width & 11 & not resolvable \\
photographed plate, $5\times1$\,m & plate size & 48 & measured \\
\midrule
\citet{khasainov2013} Fig.~9, $\lam_1$ & axis labels & 3 & not resolvable \\
\citet{presles1996} Fig.~5, sub-structure & scale bar & 5 & not resolvable \\
\citet{sturtzer2004} Fig.~2, sub-structure & none stated & --- & not resolvable \\
\bottomrule
\end{tabular}

\end{table}

The numerical foils of \citet{khasainov2013} are the sharpest case. Their
Table~1 tabulates both $\lam_1$ and $\lam_2$ for each of thirteen parameter
sets, which would make them ideal test material for the multi-scale analysis
of Sec.~\ref{sec:multiscale}; but at the published raster resolution the fine
cells span about three pixels, and no measurement is possible. The
experimental foils of \citet{presles1996} and \citet{sturtzer2004}, reproduced
as halftone prints, are limited in the same way at around five pixels per
millimetre against a sub-structure of order one millimetre.

The consequence is not that those papers are deficient --- they were typeset
to the standards of their time and their figures support the arguments made in
them. It is that the published corpus of soot foils is largely closed to
re-measurement, so that cell sizes compared across decades cannot be placed on
a common basis after the fact. Depositing the underlying images alongside the
reported value costs the authors nothing and would do more for harmonisation
than any refinement of measurement technique.

\section{Relation to contour-based automated measurement}
\label{sec:related}

\citet{jalontzki2025} published, while the present work was in preparation, a
computer vision approach to the same problem, and the two differ in ways that
are worth setting out explicitly rather than leaving to a reader to infer.
Their method binarises the record, detects closed cell contours, searches for
the admissible contour-area bounds that maximise the number of four-corner
junctions, and reports distributions of cell width \emph{and} cell length.
Ours separates the two trajectory families and measures the transverse spacing
within each. The difference is not cosmetic: one measures cells as regions,
the other measures trajectories as curves.

Four consequences follow, and they run in both directions.

\paragraph{Free quantities.} Both methods contain constants, and the
difference is in their character rather than their number.
\citet{jalontzki2025} require a structuring element for the dilation
(specified as $8 \times 8$ pixels), an Otsu threshold, denoising parameters,
and admissible contour areas $A_{\min}$ and $A_{\max}$; the last pair is
found automatically by maximising a junction count, which is a genuine
automation, while the first is a length in pixels and the working resolution
of approximately $40$ pixels per cell is selected empirically. In the present
work every length is a fraction of the cell width and the working resolution
follows from the thinnest filter (Sec.~\ref{sec:nobox}), so that nothing is
specified in pixels and nothing is adjusted per record. We do not suggest
this makes the present method better; we suggest it makes it auditable in a
way that matters for a quantity intended to be compared between
laboratories.

\paragraph{What a contour requires.} A region-based measurement needs the cell
to be closed. \citet{jalontzki2025} report the corresponding failures
honestly --- merged cells with insufficiently distinguishable borders,
fragmented shapes at high resolution, and regions of missing structure that
``simply cannot provide accurate measurements''. A spacing-based measurement
does not need closure: a trajectory that is broken, or a cell whose fourth
side was never recorded, still contributes the crossings it does have. The
converse is that a region-based method yields the cell \emph{length} directly,
which ours does not report at all. Cell length and the aspect $L/\lam$ are
physically meaningful, and this is a genuine gap in the present work rather
than a design choice.

\paragraph{What the validation is against.} Their error figures are relative
to manual measurement --- $8\,\%$ for regular and $17\,\%$ for irregular
high-resolution numerical foils, rising to $30\,\%$ at low resolution --- and
to values reported by the original authors, where they obtain $9.0\,\%$ and
$7.5\,\%$. Those are good numbers. But the reference is itself an estimate,
and one the same authors describe as carrying subjective errors of up to
$100\,\%$. The present work is validated first against records whose cell
width is known by construction (Table~\ref{tab:synth}), and only then against
reported values. We stress that on \emph{real} records the two approaches
achieve comparable agreement with the original authors: $-9\,\%$ and $-4\,\%$
here against $9.0\,\%$ and $7.5\,\%$ there. No claim of superior accuracy on
real foils is made or supported.

\paragraph{Resolution.} \citet{jalontzki2025} document a strong dependence of
the result on image resolution, measuring $4.58$, $5.98$ and \SI{7.73}{\centi\metre}
for one foil at high, medium and low resolution against a manual value of
\SI{5.66}{\centi\metre}, and select approximately $40$ pixels per cell
empirically as the best compromise. The present work fixes pixels per cell by
construction, the value following from the width of the thinnest filter
(Sec.~\ref{sec:resolution}) rather than from a search, and the resulting
insensitivity is verified across a sixteenfold change of scan resolution
(Sec.~\ref{sec:resindep}). Both approaches therefore recognise that the
working resolution governs the answer; they differ in whether it is chosen by
calibration or by design.

\paragraph{More than one cellular scale.} This is the substantive difference.
Admitting only contours between an optimised minimum and maximum area is a
decision that a record has one characteristic cell size, because a second,
much smaller population is removed by the same filter that removes artefacts.
Consistently with that, \citet{jalontzki2025} describe a bimodal cell-size
distribution as ``non-physical'' and attribute it to insufficient sampling. On
a sparsely sampled record that reading is reasonable, and small-sample
artefacts are real. But bimodality is also what a doubly cellular record
contains, as established experimentally for
nitromethane~\citep{presles1996,sturtzer2004} and for
fuel--$\mathrm{NO_2/N_2O_4}$ mixtures~\citep{joubert2008} and reproduced
numerically~\citep{khasainov2013,davidenko2011}; the plate analysed in
Sec.~\ref{sec:distribution} is bimodal over $1406$ spacings with both families
showing it independently. A method cannot distinguish the two cases if its
first step is to choose a single admissible size band, which is why
Sec.~\ref{sec:multiscale} treats the number of scales as something to be
measured rather than assumed.

\paragraph{Availability.} Their source code and data are stated as forthcoming
in an online repository. Ours is released, with the benchmarks of
Sec.~\ref{sec:results} reproducible by one command (Sec.~\ref{sec:tool}). This
is a difference of timing rather than of intent, and we record it only because
reproducibility is the subject of the paper.

A useful comparison that neither paper yet contains is a measurement of the
same records by both methods. We would welcome it, and the records used here
are listed with their sources precisely so that it can be done.

\section{A distribution, not a number}
\label{sec:distribution}

The argument of this paper is quantitative rather than rhetorical, and a
photographed plate makes it plainly. The record is a $5 \times
\SI{1}{\metre}$ experimental soot foil on which the pattern turns along the
plate, the fitted family angles swinging from $+35^\circ\!\ldots\!+65^\circ$ to
$-65^\circ\!\ldots\!-45^\circ$ between one end and the other. The measurement
returns $\lam = \SI{0.181}{\metre}$ from $1406$ spacings, with the two families
agreeing to $2\,\%$ and crossings sitting at the $82$nd percentile of ridge
strength.

Quoting that median alone would misrepresent the record in three distinct ways.

\begin{figure}[htbp]
\centering
\includegraphics[width=\textwidth]{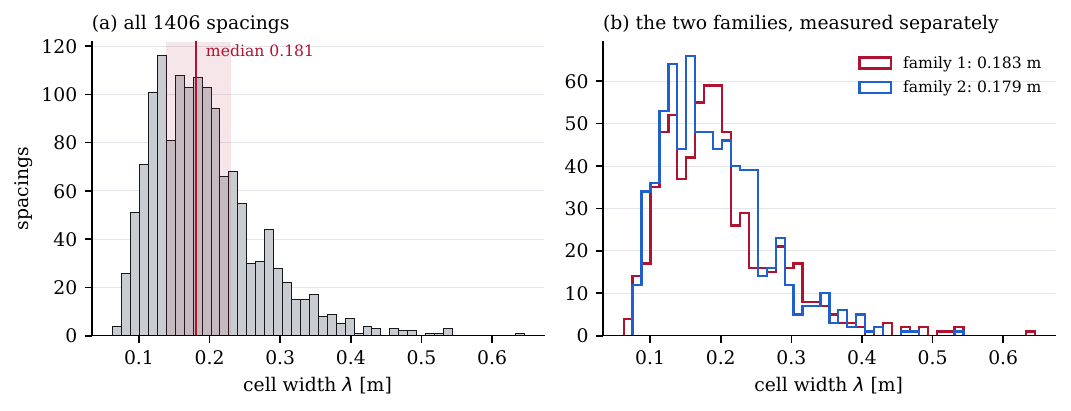}
\caption{A photographed $5 \times \SI{1}{\metre}$ soot-foil plate. (a) The
distribution of all measured spacings, with the median and interquartile
range; it is bimodal, and the median falls between the two populations.
(b) The same, separated into the two families of trajectories, which are
independent measurements of the same quantity and which show the structure
independently.}
\label{fig:plate}
\end{figure}

First, the distribution is \emph{bimodal} (Fig.~\ref{fig:plate}): there are
populations near $0.12$ and $\SI{0.19}{\metre}$, and the median falls between
them, describing neither. Both families show the structure independently, so
it is a property of the record and not of one filter.

Second, the record has no single cell width to report: the scale sensitivity is
$18$--$21\,\%$, meaning the answer moves with the scale at which the record is
examined. That is physics rather than a defect of the method --- an irregular
front carries structure over a range of scales --- but it is information that a
scalar discards.

Third, the cell size drifts systematically along the plate, the per-block
median falling from $0.20$ to $\SI{0.13}{\metre}$ downstream as the family
angles rotate. A single number averages a trend that is one of the more
physically interesting features of the record.

None of this is exotic. It is what a soot foil normally contains, and it is
the reason that ranges and order-of-magnitude qualifiers appear so often in the
literature: authors are reporting, correctly, that the quantity they measured
does not have a single value. A range, however, is a statement about
uncertainty, whereas a distribution is a statement about the record. The two
are not interchangeable, and only one of them can be compared between groups.

% =====================================================================
\section{Multi-scale records and the scale-search curve}
\label{sec:multiscale}

The curve $\lamhat(c)$ introduced in Sec.~\ref{sec:scale} was devised to choose
a working scale, but it also answers a question no single number can: how many
cellular scales does this record carry? A plateau in $\lamhat(c)$ is a range of
assumed scales over which the measurement does not depend on the assumption,
which is precisely the condition for a resolved cellular structure. A record
with one cellular scale therefore produces one plateau, and a doubly cellular
record should produce two.

To test this against a known answer we construct synthetic foils in which small
cells of width $\lam_1$ fill large cells of width $\lam_2$ everywhere, in the
manner described for nitromethane by \citet{presles1996} and reproduced
numerically by \citet{khasainov2013}. For $\lam_1 = \SI{4}{\milli\metre}$ and
$\lam_2 = \SI{20}{\milli\metre}$ the scale search returns two clearly separated
plateaus, at $19.0$--$\SI{20.0}{\milli\metre}$ and
$3.9$--$\SI{4.2}{\milli\metre}$, recovering both constructed scales to within
$5\,\%$ (Fig.~\ref{fig:scales}). The knee rule of Sec.~\ref{sec:scale}, applied
blindly, selects the \emph{coarse} plateau and reports
\SI{19}{\milli\metre} --- a correct value for the large cells and a complete
omission of the fine ones. This is the failure of the scalar report in its
sharpest form: the number is not wrong, and it is not the answer.

\begin{figure}[htbp]
\centering
\includegraphics[width=\textwidth]{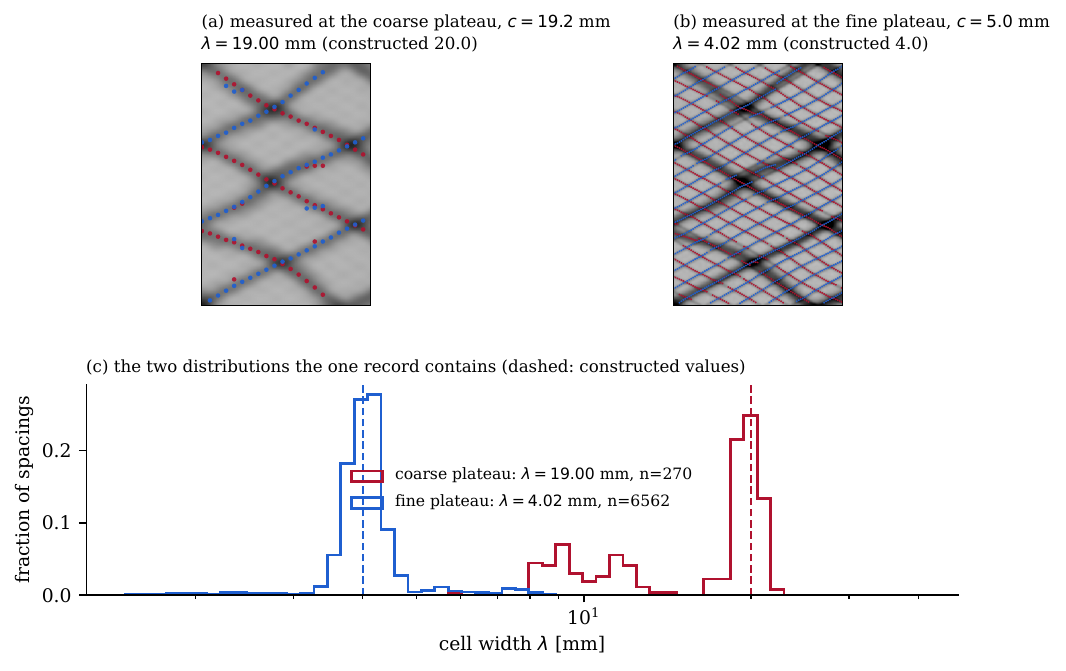}
\caption{A doubly cellular synthetic record measured at each of its two
plateaus. (a) Working scale fixed at the coarse plateau: the crossings follow
the large cells. (b) The same record at the fine plateau: the crossings follow
the network filling them. (c) The two resulting distributions, with the
constructed values dashed. The record contains both; a single measurement
reports one.}
\label{fig:double}
\end{figure}

\begin{figure}[htbp]
\centering
\includegraphics[width=\textwidth]{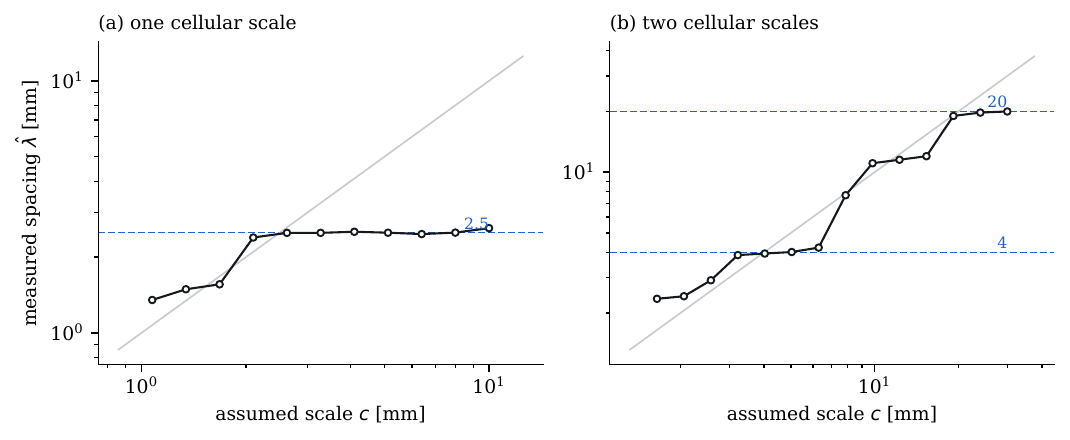}
\caption{Measured spacing $\lamhat$ against assumed scale $c$. Left: a
single-scale record produces one plateau. Right: a synthetic doubly cellular
record ($\lam_1 = 4$, $\lam_2 = \SI{20}{\milli\metre}$, dashed) produces two,
each recovering its constructed scale. The knee rule selects the coarse
plateau; the fine scale is visible only in the curve.}
\label{fig:scales}
\end{figure}

Both scales can then be measured from the one record by fixing the working
scale at each plateau in turn. Figure~\ref{fig:double} shows the result:
the same record, the crossings placed at each scale, and the two distributions
it contains. At the coarse plateau the crossings fall on the large-cell
trajectories and the distribution centres on the constructed
\SI{20}{\milli\metre}; at the fine plateau they fall on the network filling
those cells and the distribution centres on \SI{4}{\milli\metre}. Neither is a
subset of the other, and no single histogram represents the record.

\paragraph{Range of separations over which both scales are recovered.}
Table~\ref{tab:double} repeats the construction for scale separations
$\lam_2/\lam_1$ between $3$ and $10$, which spans the regime in which
\citet{khasainov2013} find a marked double structure to exist. Both
constructed scales are recovered throughout, $\lam_1$ to within $1.5\,\%$ and
$\lam_2$ to within $1.3\,\%$.

\begin{table}[htbp]
\centering
\caption{Synthetic doubly cellular foils: small cells of width $\lam_1$
filling large cells of width $\lam_2$. Both scales are read from the plateaus
of a single scale search; errors are relative to the constructed values.}
\label{tab:double}
\small
\begin{tabular}{rrrrrrr}
\toprule
$\lam_2/\lam_1$ & true $\lam_1$ & measured & error &
                  true $\lam_2$ & measured & error \\
\midrule
 3 & 4.0 & 4.01 & $+0.3\,\%$ & 12.0 & 12.00 & $\phantom{-}0.0\,\%$ \\
 4 & 4.0 & 3.94 & $-1.5\,\%$ & 16.0 & 16.00 & $\phantom{-}0.0\,\%$ \\
 5 & 4.0 & 3.98 & $-0.5\,\%$ & 20.0 & 19.75 & $-1.3\,\%$ \\
 7 & 4.0 & 3.98 & $-0.5\,\%$ & 28.0 & 27.65 & $-1.3\,\%$ \\
10 & 4.0 & 4.02 & $+0.5\,\%$ & 40.0 & 39.50 & $-1.3\,\%$ \\
\bottomrule
\end{tabular}
\end{table}

One caveat follows from the same experiment and should be stated plainly. The
crossover between the two plateaus is gradual, and a naive automatic detector
of flat regions also reports intermediate values within it --- near
$\lam_2/1.8$ in these cases. Deciding which plateaus correspond to cellular
scales therefore requires the curve to be examined rather than reduced to a
list, which is why the curve itself is written out with every measurement. We
regard this as the correct division of labour: the method locates candidate
scales and reports the evidence; it does not assert how many cellular
structures a record possesses.

\paragraph{Published doubly cellular records.} We then attempted the same
analysis on published records known to be doubly cellular, and report a
negative result. For the rich $\mathrm{H_2}$--$\mathrm{NO_2/N_2O_4}$ foil of
\citet{davidenko2011} as reproduced by \citet{mevel2018}, the curve
$\lamhat(c)$ declines monotonically from $3.75$ to
$\SI{0.48}{\milli\metre}$ over the search range without developing a plateau
anywhere. The scale sensitivity is $25\,\%$, so the method flags the record
rather than returning a confident value, and the single number it would
otherwise report, $\SI{0.68}{\milli\metre}$, should not be quoted as a cell
size. The numerical foils of \citet{khasainov2013}, for which both scales are
tabulated by the authors, cannot be analysed at all: the fine cells span about
three pixels in the published raster.

In neither case is the obstacle the method. It is that the printed figure
retains too little of the record: a structure whose two scales differ by one
to two orders of magnitude cannot survive reproduction at a few hundred pixels
across. This is the practical form of the harmonisation problem. Cell sizes
are compared across decades of literature, but the evidence behind them is
published at a resolution that forecloses re-measurement, and no amount of
improvement in measurement technique recovers information that the archived
record no longer contains. Depositing the underlying images alongside the
reported value would change this at no cost to the authors.

% =====================================================================
\section{Availability}
\label{sec:tool}

\sootviz{} is released under the MIT licence at
\url{https://github.com/fedres/sootviz}. The benchmarks of
Sec.~\ref{sec:validation} are reproduced by a single command, and the figures
behind them are published at
\url{https://fedres.github.io/sootviz/benchmarks/}. The same code runs in a
browser at \url{https://fedres.github.io/sootviz/} through WebAssembly, so a
record can be measured without installing anything and without the image
leaving the machine it is opened on; this matters for unpublished data, which
is most of it.

Every run writes the distribution of spacings, the per-block table of angles
and cell widths, the scale-search curve, the three checks of
Sec.~\ref{sec:checks}, and an overlay of the measured crossings on the record
so that the count can be verified by eye. We regard that last item as part of
the measurement rather than as decoration: a cell size that cannot be traced
back to marks on a record is not reproducible, whatever its stated precision.

% =====================================================================
\section{Conclusions}
\label{sec:conclusions}

\begin{enumerate}
\item A soot foil records a distribution of cell widths, and in some mixtures
two distributions at once. Reporting a single number discards that structure
and, on a doubly cellular record, silently selects a scale.

\item The measurement described here recovers known cell widths to
$0.3$--$3.7\,\%$ on synthetic records, is insensitive to illumination, grain
and faint contrast at the level of one per cent, and does not depend on scan
resolution.

\item Measured blind from published figures it agrees with the values the
original authors report for the same records to $-9\,\%$ and $-4\,\%$, and
reproduces the bounds and ordering of a study that reported only a range.

\item The scale-search curve $\lamhat(c)$ detects how many cellular scales a
record carries, recovering both scales of a synthetic doubly cellular lattice
to within $5\,\%$ where the scalar report returns only the coarser.

\item Published figures are often too coarse for their own cell sizes to be
re-measured. Depositing the underlying records would do more for harmonisation
than any refinement of measurement technique.

\item Compared with the contour-based computer vision approach of
\citet{jalontzki2025}, the present method agrees with originally reported
values to a comparable degree on real records, and no claim of better
accuracy there is supported. Its advantages are elsewhere: validation against
constructed rather than estimated references, insensitivity to scan
resolution by design rather than by calibration, validity checks reported
with every result, and the ability to detect more than one cellular scale
instead of presupposing one. Its clearest deficiency relative to that work is
that it does not measure cell length, and therefore says nothing about the
aspect $L/\lam$.

\item The obvious next step is one neither paper yet contains: the same
records measured by both methods, and by the spectral and autocorrelation
methods that preceded both. The records used here are listed with their
sources so that this can be done without our participation.
\end{enumerate}

\section*{Acknowledgements}

\sootviz{} was designed and built by K.~Thyagarajan at Strawhat CFD, where it
was developed alongside the group's compressible reacting-flow solver work and
is maintained as an open tool.

We thank the authors of the studies whose published figures served as test
material here --- R.~M\'evel and S.~Gallier, S.~Taileb and co-workers, and the
groups of H.-N.~Presles and D.~Desbordes --- for reporting their cell sizes
explicitly enough that an independent measurement could be checked against
them. The negative results of Sec.~\ref{sec:remeasure} concern the resolution
at which figures were typeset and reproduced, and are not a criticism of those
works.

\section*{Declaration of generative AI use}
AI assistance was used for structuring and formatting the manuscript and for
the plotting scripts used to produce the figures. The method, its
implementation, the validation design and all numerical results are the
authors' own, and all numbers reported were produced by the released code.

\bibliographystyle{unsrtnat}
\bibliography{refs}

\end{document}